\documentclass[aps,prd,superscriptaddress,nofootinbib]{revtex4-2}

\usepackage[T1]{fontenc}
\usepackage{amsfonts,amssymb,amscd,amsmath}
\usepackage{dcolumn}
\usepackage{bm}
\usepackage[dvipsnames]{xcolor}
\usepackage{graphicx}
\usepackage{verbatim}
\usepackage[caption=false]{subfig} 
\usepackage[normalem]{ulem}

\newcommand{\be}{\begin{equation}}
\newcommand{\ee}{\end{equation}}

\usepackage[colorlinks=true,linkcolor=blue,citecolor=blue,urlcolor=blue]{hyperref}

\begin{document}
\title{Higher--twist corrections to the longitudinal structure function at high--inelasticity limit $y=1$ ($x=Q^2/s$)}

\author{G. R. Boroun}%
\email{ boroun@razi.ac.ir }
\affiliation{Department of physics, Razi University, Kermanshah
67149, Iran}

 \author{Yan B. Bandeira }
\email{ybueno@if.usp.br}
\affiliation{Instituto de Física - Universidade de São Paulo Rua do Matão 1371 - CEP 05508-090 \\ Cidade Universitária, São Paulo - Brasil}

\date{\today}

\begin{abstract}
At high inelasticity, $y=1$, the reduced cross section becomes
$\sigma_r=F_2-F_L$, so that a nonvanishing $F_L$ directly affects the extraction of $F_2$. A systematic analysis of the convergence of the twist expansion of $F_L$ along the high-inelasticity boundary is still missing. In this paper, we investigate this question in the GBW color-dipole model, along $x=Q^2/s$, including quark-mass effects in the effective expansion parameter $\xi=Q_{s,A}^2/Q^2$ and a phenomenological extension to nuclear targets with $Q_{s,A}^2=A^{1/3}Q_{s,p}^2$. The truncated predictions are compared with the full result and with the HERA extraction of $F_L$. We find that the TW$_{2+4}$ truncation reproduces the full prediction only for $\xi<1$, with the truncation error growing as $\xi\to1^{-}$. Quark masses reduce $F_L$ at fixed $Q^2$ and shift the critical line towards lower $Q^2$, while the nuclear enhancement of the saturation scale shifts it towards larger $Q^2$. The comparison with HERA shows that the truncated expansion describes the data in the region $\xi<1$ and fails at low $Q^2$, where the full result is required. These results provide a systematic assessment of the validity domain of the twist expansion and identify the kinematic regions where future electron-ion colliders can probe nonlinear QCD.
\end{abstract}

\maketitle
\section{Introduction}\label{sec:Intro}
The longitudinal structure function $F_L(x,Q^2)$ is a fundamental observable in deep inelastic scattering (DIS). In the naive parton model it vanishes identically~\cite{Callan:1969uq}, since massless spin-$1/2$ partons cannot couple to a longitudinally polarized virtual photon. A nonvanishing $\FL$ therefore signals physics beyond the naive parton picture: at leading order in QCD it is generated by photon--gluon fusion,
which makes it particularly sensitive to the gluon distribution at small $x$. This sensitivity is one of the main motivations for measuring $F_L$ at future high-energy lepton-hadron colliders such as the Large Hadron--Electron Collider (LHeC)~\cite{LHeC:2020van} and the Electron--Ion Collider (EIC)~\cite{AbdulKhalek:2021gbh}, where the kinematic coverage
extends to smaller $x$ and, for the EIC, to nuclear targets.
\par 
The sensitivity of $\FL$ to the gluonic sector is particularly relevant at high inelasticity. In the single-photon-exchange approximation, the reduced
cross section is $
\sigma_r=F_2-\frac{y^2}{Y_+}F_L$, for $Y_+=1+(1-y)^2$,
so that the coefficient of $F_L$ reaches its maximum at $y=1$, where $x_{\rm min}=Q^2/s$ and $ \sigma_r = F_2-F_L$. The turnover observed in the HERA data at low $Q^2$ and low $x$ is naturally attributed to a non-negligible
$F_L$ in this region, and understanding $F_L$ at high $y$ is therefore essential for a reliable extraction of $F_2$ from the HERA data and for assessing whether the observed turnover is compatible with standard linear QCD evolution, with higher-twist corrections, or with the onset of nonlinear dynamics.
\par
In the color-dipole picture, $F_L$ is obtained by convolving the
longitudinally polarized photon wave function with the dipole--target cross section. The dipole--target amplitude resums multiple scattering, and expanding it in powers of the saturation scale provides a model-dependent representation of higher-twist corrections. Nonlinear approaches based on the Color Glass Condensate (CGC)~\cite{CGC} resum these corrections to all
orders in $1/Q^2$, in contrast to linear approaches based on collinear factorization and DGLAP evolution~\cite{dglap}, which are usually formulated at leading twist. The difference between linear and nonlinear predictions is expected to increase at low $Q^2$ and small $x$, and previous studies have shown that higher-twist contributions to the proton structure become
comparable to the leading-twist ones at $Q^2\approx2~\mathrm{GeV}^2$ and $x\approx10^{-5}$~\cite{Motyka:2017xgk,Abt:2016vjh}. The longitudinal channel is particularly sensitive to these corrections~\cite{Bartels:2000hv}, which makes $\FL$ a natural probe of the transition between the linear and nonlinear regimes.
\par
Building on the twist expansion of Ref.~\cite{Yan}, we focus here on the high-inelasticity kinematic boundary $y=1$, i.e.\ $x=Q^2/s$, where the reduced cross section reduces to $F_2-F_L$ and the sensitivity to the longitudinal channel takes its highets value. We quantify the convergence of the twist
series along this boundary, include the quark-mass dependence of the effective expansion parameter $\xi$, compare the truncated predictions with the HERA $F_L$ extraction, and determine the critical lines $\xi_A=1$ for future electron-ion colliders. In contrast to the general $(x,Q^2)$ mapping of Ref.~\cite{Yan}, the emphasis here is on the kinematic limit where the longitudinal channel is least suppressed.
\par 
This paper is organized as follows. In Section~II we review the DIS kinematics and the color-dipole formalism, and present the twist expansion of $F_L$. In Section~III we present our results: the comparison with HERA data for the $Q^2$-dependence of $\FL$ at high inelasticity, $x=Q^2/s$, the impact of the quark flavors, and the predictions for future electron-hadron
colliders for different mass numbers $A$. In Section~IV we summarize our main results and conclusions.

\section{Formalism}\label{sec:Formalism}
We consider the inclusive deep inelastic scattering (DIS) process
$l(k_1)+N(p_1)\to l'(k_2)+X(p_2)$, where $k_1$ and $k_2$ are the lepton momenta, $p_1$ is the incoming nucleon momentum, and $X$ denotes the hadronic final state. The exchanged gauge boson carries momentum $q=k_1-k_2$, with virtuality $Q^2=-q^2$. The standard DIS variables are the inelasticity $y$ and the Bjorken variable $x$,
\begin{eqnarray}
y&=&\frac{p_1\cdot(k_1-k_2)}{p_1\cdot k_1},
\\ 
x&=&\frac{Q^2}{s y},
\end{eqnarray}
where $s=(k_1+p_1)^2$ is the center-of-mass energy squared. In the nuclear case, $s$ denotes the $eN$ center-of-mass energy per nucleon; the nuclear effects are encoded in the saturation scale $Q_{s,A}^2$, not in $s$.
\par 
For neutral-current DIS mediated by photon exchange, the double differential cross section is
\begin{eqnarray}\label{NCcross-section}
\frac{d^2\sigma}{dx\,dQ^2}
&=&
\frac{2\pi\alpha_{\rm em}^2 Y_+}{x Q^4}
\left(
F_2-\frac{y^2}{Y_+}F_L
\right),
\end{eqnarray}
where $\alpha_{\rm em}$ is the fine-structure constant,
$Y_+=1+(1-y)^2$, and $F_2$ and $F_L$ are the proton structure functions. Most of the information on the nucleon dynamics is encoded in $F_2$, which gives the dominant contribution to the DIS cross section over most of the kinematic range and can be written as the sum of the transverse and longitudinal structure functions, $F_2=F_T+F_L$. The longitudinal structure function $F_L$ vanishes in the naive parton model and is generated at leading order in QCD by photon-gluon fusion, which makes it particularly sensitive to the gluon distribution at small $x$. In the color-dipole picture, $F_T$ and $F_L$ are obtained by convolving the transverse and longitudinal photon wave functions with the dipole cross
section.
\par
The longitudinal structure function $F_L$ and the logarithmic slope of $F_2$, $\partial F_2/\partial\ln Q^2$, are sensitive to the gluon and sea quark distributions over a wide range of $x$ and $Q^2$. In the single-photon-exchange approximation, $F_L$ measures the response of the nucleon to longitudinally polarized virtual photons. Although it vanishes in the naive parton model, $F_L$ receives a leading-twist contribution at
order $\alpha_s$, generated by photon-gluon fusion, $g\to q\bar q$. At small $x$, this contribution makes $F_L$ a particularly clean probe of the gluon distribution. 
\par
At high inelasticity, $y=1$, the prefactor of $F_L$ in
Eq.~\eqref{NCcross-section} equals unity, so that the longitudinal
contribution to the double differential cross section is enhanced. The double differential cross section is related to the reduced cross section $\sigma_r$, which exhibits a turnover towards lower values at low $x$ and low $Q^2$~\cite{Taylor}. At $y=1$, the coefficient of $F_L$ in $\sigma_r$ reaches its maximum and $\sigma_r=F_2-F_L$. A nonvanishing $F_L$ therefore directly reduces $\sigma_r$; this is the region where the longitudinal channel is least suppressed and where higher-twist corrections to $F_L$ can most strongly affect the extraction of $F_2$.

\begin{figure}[b]
    \centering
    \includegraphics[scale=0.35]{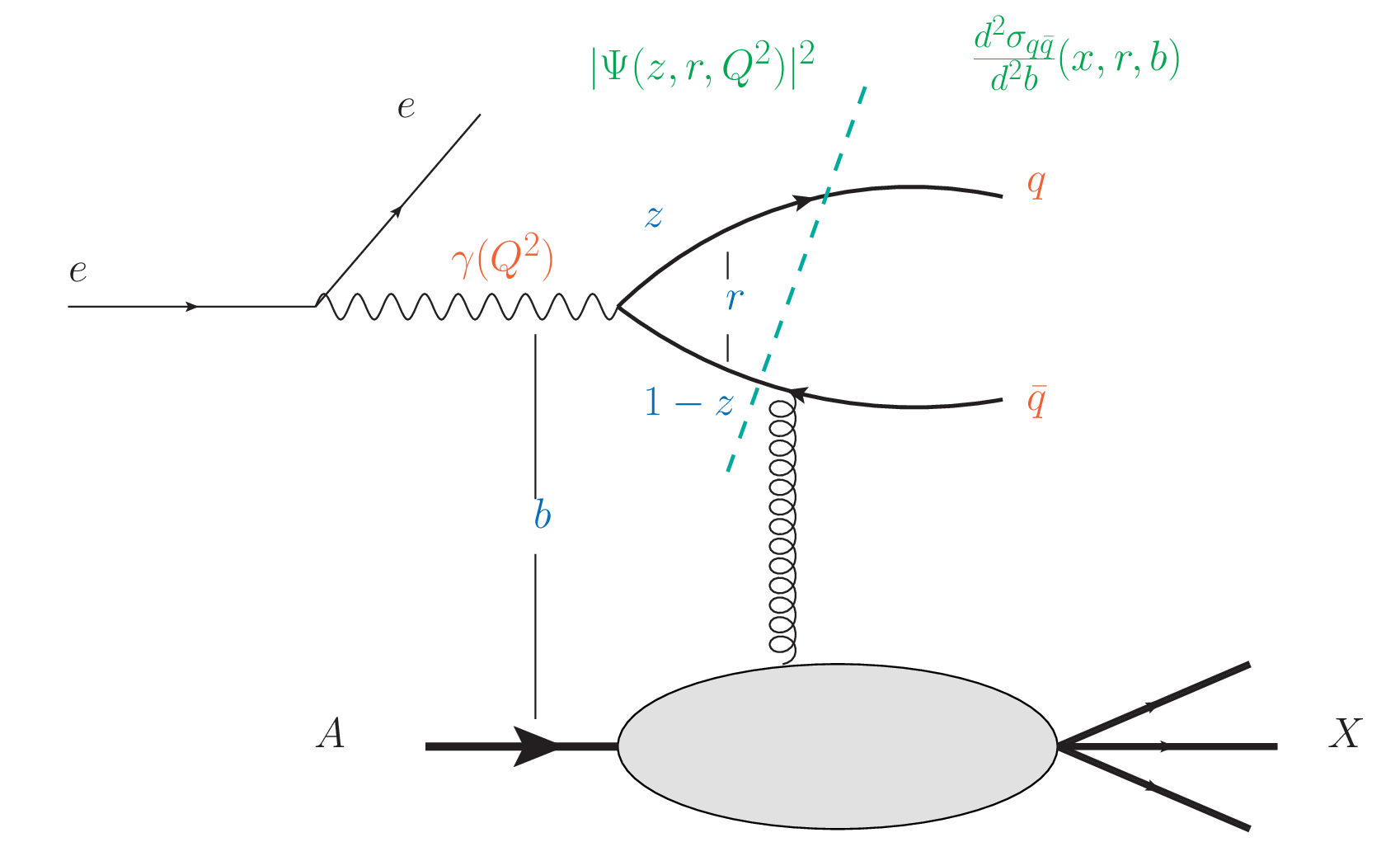}
    \caption{Representation of the deep inelastic scattering on nuclei in the dipole formalism. Adapted from Ref.~\cite{Yan}}
    \label{Fig:diagram}
\end{figure}

The decomposition of the hadronic tensor into transverse and longitudinal projectors makes explicit that $F_T$ and $F_L$ probe different polarization states of the virtual photon. In the single-photon-exchange approximation, the hadronic tensor can be written as
\begin{eqnarray}\label{W_eq}
W^{\mu\nu}(x,Q^2)
&=&
\epsilon_T^{\mu\nu}F_T(x,Q^2)
+
\epsilon_L^{\mu\nu}F_L(x,Q^2)\, ,
\end{eqnarray}
where $\epsilon_T^{\mu\nu}$ and $\epsilon_L^{\mu\nu}$ are the transverse and longitudinal projectors. The leptonic tensor $L_{\mu\nu}$ is fixed by the lepton kinematics and is independent of this decomposition. For $4x^2m_N^2\ll Q^2$, the transverse and longitudinal structure functions are related to the standard DIS structure functions by
\begin{eqnarray}
\label{FLT_eq}
F_T(x,Q^2)=2xF_1(x,Q^2)\, ,
\qquad
F_L(x,Q^2)=F_2(x,Q^2)-2xF_1(x,Q^2)\, ,
\end{eqnarray}
so that $F_2=F_T+F_L$. The structure functions can be expressed in terms of the $\gamma^*h$ cross sections as
\begin{eqnarray}
\label{SigmaTL_eq}
F_{T,L}(x,Q^2)
&=&
\frac{Q^2}{4\pi^2\alpha_{\rm em}}\sigma_{T,L}(x,Q^2)\, .
\end{eqnarray}
\par 
In the color-dipole picture, $\sigma_T$ and $\sigma_L$ are obtained by convolving the transverse and longitudinal photon wave functions with the dipole cross section. At the hadron rest frame, the DIS process can be viewed as a succession in time of three factorized subprocesses: (i) the emission of a virtual photon by the electron, $|e\rangle \rightarrow |e\gamma\rangle$; (ii) the fluctuation of the virtual photon into a quark--antiquark pair of transverse
separation $\mathbf{r}\sim1/Q$ long before the interaction,
$|e\gamma\rangle \rightarrow |e q\bar{q}\rangle$; and (iii) the
propagation of the resulting color dipole through the gluonic field of the nucleus. In the high-density regime, multiple scatterings of the dipole with the nucleus become relevant and must be resummed. In this frame, the structure functions factorize as (see Fig.~\ref{Fig:diagram})

\begin{eqnarray}
    F_{L,T} (x,Q^2) & = & \frac{Q^2}{4\pi^2\alpha_{\text{em}}} \sigma_{L,T}^{\gamma^*p}(x,Q^2) \nonumber \\
& = & \frac{Q^2}{4\pi^2\alpha_{\text{em}}} \int dz \int d^2\mathbf{r} \int d^2\mathbf{b} \,\, |\Psi_{L,T}(z,\mathbf{r},Q^2)|^2 \, \frac{d^2 \sigma}{d^2\mathbf{b}} (x,\mathbf{r},\mathbf{b}) \,\,,
\label{Eq:fs}
\end{eqnarray}
where $\mathbf{r}$ denotes the transverse size of the dipole\footnote{At small $r$, the dipole cross section grows
quadratically and saturates at large $r$.}, $z$ is the longitudinal momentum fraction carried by the quark, $\mathbf b$ is the transverse distance from the center of the nucleus to the center of mass of the $q \bar{q}$  dipole and  $\Psi_{T,L}$ are the wave functions of the  photon corresponding to their transverse  or longitudinal polarizations which are determined from light cone perturbation theory and read as

\begin{eqnarray}
    \left| \Psi_T \right|^2 &=& { 6 \alpha_{em} \over 4 \pi^2} \sum_f e^2_f \left\{ 
       [z^2 + (1-z)^2]\epsilon^2 \mathrm{K}^2_1(\epsilon\mathbf{r}) +
       m^2_f \mathrm{K}^2_0(\epsilon\mathbf{r})
    \right\} \, \, , \\ 
    \left| \Psi_L \right|^2 &=& 
        { 6 \alpha_{em} \over \pi^2} \sum_f e^2_f \left\{ 
        Q^2 z^2(1-z)^2\mathrm{K}^2_0(\epsilon\mathbf{r})
    \right\} \, \, ,
\end{eqnarray}
where $\epsilon^2 = z(1-z)Q^2 + m^2_f$ and $\mathrm{K}_{0,1}$ are the McDonald functions and the summation is performed over the quarks flavors.
\par
The quantity $d^2\sigma/d^2\mathbf{b}$ encodes the small-$x$ QCD dynamics of the dipole--nucleus interaction~\cite{hdqcd}. Models based on the Color Glass Condensate (CGC) formalism~\cite{CGC} describe a wide set of observables in $ep$, $pp$, $pA$ and $AA$ collisions, although the impact-parameter dependence and the role of next-to-leading-order corrections remain under active investigation~\cite{Bendova:2022xhw,Bendova:2020hkp}. In this exploratory study we are interested in the impact of higher-twist corrections on inclusive observables relevant to current $ep$ and to future $eA$ colliders. We therefore assume that the impact-parameter dependence of $d^2\sigma/d^2\mathbf{b}$, which we treat as a phenomenological input, factorizes, with its dependence on the saturation scale given by the model of Ref.~\cite{Golec1}. We write
\par 
\begin{eqnarray}
\frac{d^2\sigma}{d^2\mathbf b} (x,\mathbf r,\mathbf b) = 2 \, (1 - e^{ - r^2 Q_{s,A}^2(x) /4}) S(\mathbf b) \,\,,
\label{Eq:dA}
\end{eqnarray}
where $r\equiv|\mathbf{r}|$, $Q_{s,A}(x)$ is the saturation scale of the nucleus and $S(\mathbf{b})$ is the profile function in impact-parameter space, which encodes the transverse distribution of the target. In the dipole picture, the nuclear saturation scale is expected to scale as $Q_{s,A}^2=A^{\alpha}Q_{s,p}^2$ with $\alpha\simeq1/3$, and the nuclear transverse area as $\int d^2\mathbf{b}\,S(\mathbf{b})\propto A^{2/3}$. To
simplify our analysis and to make contact with previous studies, we assume $\alpha=1/3$, $Q_{s,p}^2=Q_0^2(x_0/x)^{\lambda}$, and $\int d^2\mathbf{b}\,S(\mathbf{b})=\sigma_0^A/2=A^{2/3}\sigma_0/2$. With this normalization, the integrated dipole--nucleus cross section is
\begin{eqnarray}
\sigma_{\rm dip}^A(x,r)
&=&
\sigma_0^A\left[1-\exp\left(-\frac{r^2Q_{s,A}^2(x)}{4}\right)\right].
\end{eqnarray}
The values of $\sigma_0$, $Q_0$, $x_0$ and $\lambda$ are taken from the fits to HERA $ep$ data of Ref.~\cite{Golec3}, for the different quark-mass assignments summarized in Table~\ref{table:table1}. These assumptions imply that the results derived in Ref.~\cite{Bartels:2000hv} can be directly
generalized to a nuclear target, following Ref.~\cite{Yan}. We stress that the impact-parameter factorization is a phenomenological assumption, not a first-principles result of QCD.

\begin{table}[t]
\centering \caption{The coefficient values summarized due to the
results in Ref.\cite{Golec3}.}\label{table:table1}
\begin{minipage}{\linewidth}
\renewcommand{\thefootnote}{\thempfootnote}
\centering
\setlength{\tabcolsep}{8pt}
\def\arraystretch{1.75}
\begin{tabular}{|l|c|c|c|c|c|c|c|} \hline
 fit &  $m_{l}[\mathrm{GeV}]$  &  $m_{c}[\mathrm{GeV}]$ & $m_{b}[\mathrm{GeV}]$  & $\sigma_{0}[\mathrm{mb}]$  & $\lambda$ &  $x_{0}/10^{-4}$  & $\chi^2/N_{\mathrm{dof}}$  \\
\hline
0 &  0.14 &  - & - &  $23.58{\pm}0.28$ & $0.270{\pm}0.003$ & $2.24{\pm}0.16 $ & 1.83  \\
1 &  0.14 &  1.4 & - &  $27.32{\pm}0.35$ & $0.248{\pm}0.002$ & $0.42{\pm}0.04 $ & 1.60  \\
2 &  0.14 &  1.4 & 4.6 &  $27.43{\pm}0.35$ & $0.248{\pm}0.002$ & $0.40{\pm}0.04 $ & 1.61  \\
\hline\noalign{\smallskip}
\end{tabular}
\end{minipage}
\end{table}

In Refs.~\cite{Bartels:2000hv,Yan}, a Mellin transform is used to perform the convolution analytically and to organize the result as a power series in $\xi\equiv Q_{s,A}^2/Q^2$. The nuclear-enhanced power corrections to the structure functions, which enter through the saturation scale, are then systematically expanded in powers of $\xi$. This expansion, obtained from the
Mellin transform, provides a model-dependent representation of the
power-suppressed multiple-scattering corrections that, in the OPE, are organized by twist. In the OPE framework for DIS, the structure functions are expanded in powers of $1/Q^2$, with each power associated with a definite twist $\tau=2,4,6,\dots$, the leading twist being $\tau=2$~\cite{Ellis}. It should be emphasized that the expansion in $\xi$ is not the OPE twist
decomposition: in the OPE, twist is defined as the dimension minus the spin of a local QCD operator, and different twists involve independent coefficient functions and hadronic matrix elements. The terms generated by the eikonal expansion are instead the terms of an expansion of a particular dipole
amplitude and should not be identified with the OPE twist decomposition. Using this Mellin transform approach, the longitudinal structure function is written as~\cite{Bartels:2000hv,Yan}
\begin{eqnarray}
\label{FL_eq}
F_{L}(x,Q^2)&=&\sum_{k=1}^{4} F^{\tau=2k}_{L}(x,Q^2)\, ,
\end{eqnarray}
where $\tau=2$ is the leading twist contribution and the higher-order terms correspond to twist-4, twist-6 and twist-8. In complete form, the longitudinal structure function, obtained from the analysis of twist-2, 4, 6 and 8, reads
\begin{eqnarray}
\label{FLn_eq}
F_{L}^{A}(x,Q^2)
&=&
\frac{Q^2}{4\pi^2\alpha_{\rm em}}A^{2/3}\sigma_{0}
\sum_f e_{f}^{2}\frac{\alpha_{\rm em}}{\pi}
\sum_{k=1}^{4}\eta_{2k}\xi^{k}\, ,
\end{eqnarray}
with the coefficient functions $\eta_{2k}$, according to
Refs.~\cite{Bartels:2000hv,Yan}, given by
\begin{eqnarray}
\label{An_eq}
\begin{aligned}
\eta_{2} &= 1\,,\\
\eta_{4} &= -\frac{94}{75}+\frac{4}{5}\psi(3)-\frac{4}{5}\ln\frac{1}{\xi}\,,\\
\eta_{6} &= \frac{654}{1225}-\frac{36}{35}\psi(4)+\frac{36}{35}\ln\frac{1}{\xi}\,,\\
\eta_{8} &= -\frac{1636}{18375}+\frac{48}{175}\psi(5)-\frac{48}{175}\ln\frac{1}{\xi}\,.
\end{aligned}
\end{eqnarray}
We note that, in the dipole model, the leading term in the $\xi$ expansion is itself proportional to $\xi=Q_{s,A}^2/Q^2$; this is a model-dependent feature of the eikonal amplitude and should not be confused with the $Q^2$-dependence of the leading OPE twist. For $\xi \ll 1$, the first terms of the series
dominate; for $\xi \sim 1$, the truncated series loses theoretical control and the full eikonal result must be used.
\par 

\begin{figure}[t]
\centering
\subfloat[\label{Fig1_a}]{\includegraphics[width=0.45\textwidth]{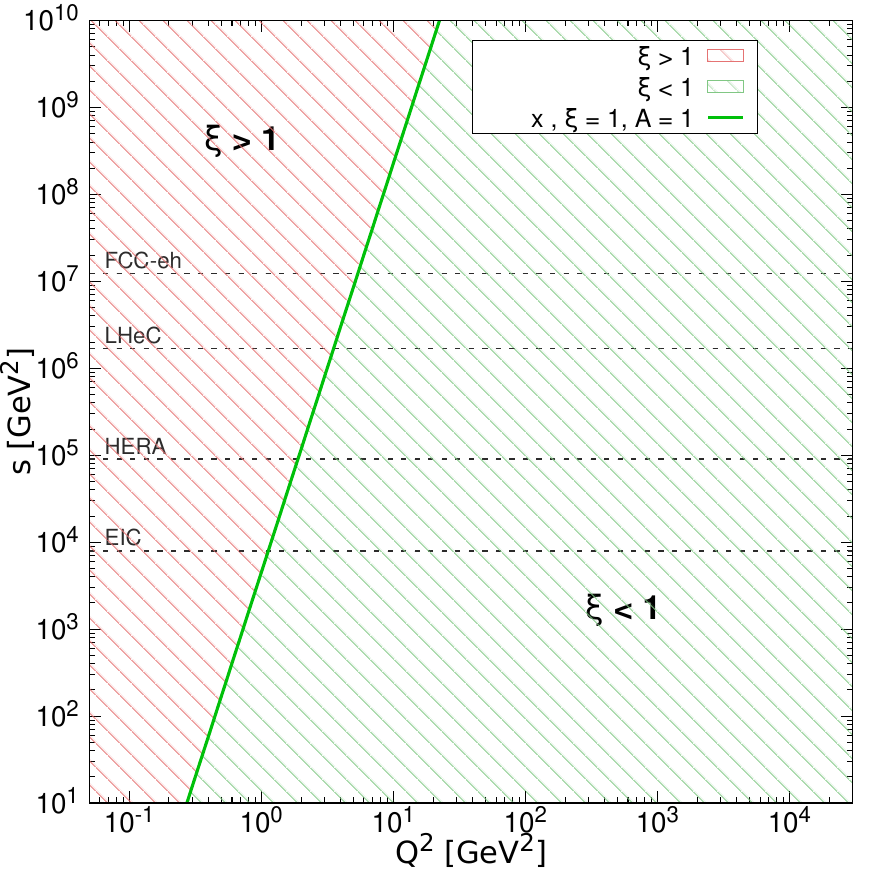}}
\subfloat[\label{Fig1_b}]{\includegraphics[width=0.45\textwidth]{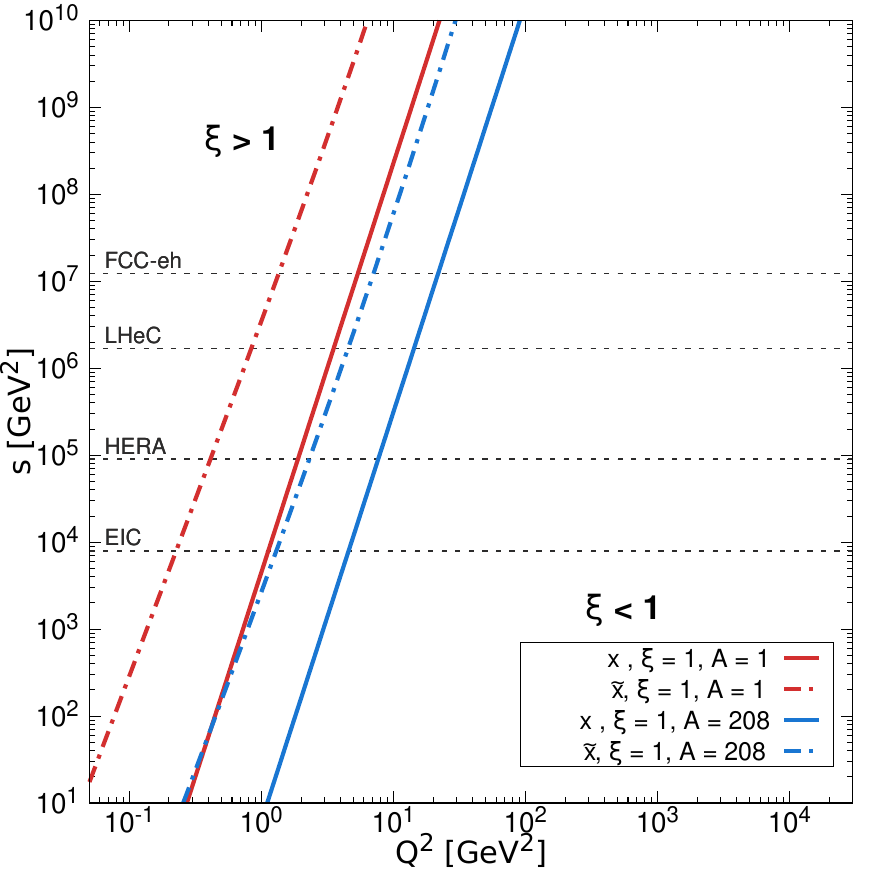}}
\caption{
The $\xi$ dependence on virtuality $Q^2$ and the center-of-mass energy $\sqrt{s} $, in panel (a), the regions drawn in green and red represent the regions where $\xi < 1$ and $\xi > 1$ respectively. The solid line corresponds to  $\xi = 1$. In panel (b), a comparison between the $m_f$ and $A$ the dependence is presented. The EIC, HERA, LHeC, and FCC-eh center-of-mass energies are indicated with four dotted (light gray) curves. The physically accessible region for each collider is bounded by the corresponding dotted line.
}
\label{Fig1}
\end{figure}

At the kinematic boundary $x_{\min}=Q^2/s$, the reduced cross section reduces to $\sigma_r=F_2-F_L$, so that the coefficient of $F_L$ takes its largest value and the longitudinal channel is least suppressed~\cite{Taylor,Boroun1n}. Using the saturation-scale definition, the expansion parameter $\xi$ at $x_{\min}=Q^2/s$ can be written as
\begin{eqnarray}
\label{Xi_eq}
\xi&=&A^{1/3}\frac{Q_{0}^{2}}{Q^2}\left(\frac{s x_{0}}{Q^2}\right)^\lambda \, .
\end{eqnarray}
\par 
The effect of the dipole quark masses can be included in the dipole cross section by replacing the Bjorken variable with the effective one, $x\to\tilde{x}=x\left(1+4m_{f}^{2}/Q^2\right)$. At $x_{\min}=Q^2/s$, this replacement gives
\begin{eqnarray}
\label{Xim_eq}
\xi&=&A^{1/3}\frac{Q_{0}^{2}}{Q^2}
\left(\frac{s x_{0}}{Q^2}\right)^\lambda
\left(1+\frac{4m_{f}^{2}}{Q^2}\right)^{-\lambda} \, .
\end{eqnarray}
The values of the fit parameters $x_0$ and $\lambda$ depend on the quark-mass assignment used in the fit to the HERA $ep$ data, as summarized in Table~\ref{table:table1}. For massless quarks, the condition $\xi=1$ gives
\begin{eqnarray}
\label{Qcrit_eq}
Q^2_{\rm crit}
&=&
\Big[A^{1/3}Q_0^2(s x_0)^\lambda\Big]^{1/(1+\lambda)},
\end{eqnarray}
so that $Q^2_{\rm crit}\propto s^{\lambda/(1+\lambda)}$ and
$Q^2_{\rm crit}\propto A^{1/[3(1+\lambda)]}$. The quark-mass correction reduces $\xi$ at fixed $Q^2$ and therefore shifts $Q^2_{\rm crit}$ towards lower values; for $m_f^2\ll Q^2_{\rm crit}$ the shift is $\Delta Q^2_{\rm crit}\simeq 4\lambda m_f^2/(1+\lambda)$.
\par 
It is important to emphasize that the expressions above are under theoretical control only for $\xi\lesssim1$, i.e.\ for $Q^2\gtrsim Q_{s,A}^2$, and near the transition line between the linear and nonlinear regimes, characterized by $\xi\simeq1$ or $Q^2\simeq Q_{s,A}^2$. For $\xi>1$, the truncated series in powers of $\xi$ is no longer systematically improvable, and the full eikonal result must be used. Since the saturation scale increases with the atomic number and with decreasing $x$, these expressions should be used with care for large nuclei, low $Q^2$ and small $x$. A more detailed analysis of the region of validity of the nuclear saturation-scale expansion can be found in Ref.~\cite{Yan}.
\par 
At large $Q^2$ and not too small $x$, the linear (dilute) regime corresponds to $\xi\ll1$, i.e.\ $Q^2\gg Q_{s,A}^2$. As $Q^2$ decreases or $x$ becomes smaller, one approaches the transition line $\xi\simeq1$, characterized by $Q^2\simeq Q_{s,A}^2$. For small $Q^2$ and very small $x$, one enters the nonlinear (dense) regime with $\xi>1$, i.e.,
$Q^2<Q_{s,A}^2$, often referred to as the Pomeron region~\cite{Bartels:2000hv}. In Fig.~\ref{Fig1_a}, for $n_f=4$, we show the regions $\xi<1$ (green hatching) and $\xi>1$ (red hatching) in the $(Q^2,\sqrt{s})$ plane at the kinematic boundary $x=Q^2/s$, for the EIC, HERA, LHeC and FCC-eh center-of-mass energies $\sqrt{s}=89~\mathrm{GeV}$, $300~\mathrm{GeV}$, $1.3~\mathrm{TeV}$ and $3.5~\mathrm{TeV}$, respectively. The solid line corresponds to the critical line $\xi=1$, which separates the two regions. In Fig.~\ref{Fig1_b}, we show how the critical line is modified by the inclusion of the quark masses and/or of a nuclear target. The critical line shifts towards lower $Q^2$ when $\xi$
is rescaled by the quark-mass factor, decreasing the critical
point which is defined as the intersection between the collider center-of-mass energy and the critical line. In contrast, the critical line moves towards larger $Q^2$ as the mass number increases from $A=1$ (proton) to $A=208$ (Pb); for $\lambda\simeq0.25$, this corresponds to a factor of
about $4$ in $Q^2_{\rm crit}$.
\par
The region above the critical line, $\xi<1$, corresponds to the linear regime, where the expansion of the inclusive cross sections in powers of $\xi$ is under theoretical control. We note that at $x_{\min}=Q^2/s$ the expansion parameter behaves as $\xi\propto(Q^2)^{-1-\lambda}$, so that the series is in powers of $\xi$ rather than in simple powers of $1/Q^2$.
The results at $x_{\min}=Q^2/s$ can therefore be used to estimate the region of validity of the twist expansion at high inelasticity and to bound, for a given $\sqrt{s}$ and mass number, the onset of the nonlinear regime. We conclude that, for the center-of-mass energies of the colliders shown in Fig.~\ref{Fig1}, the truncated twist expansion is not reliable for
$Q^2<Q^2_{\rm crit}$. This does not mean that higher-twist dynamics is absent in this region, but that it cannot be reconstructed by the first few terms of the power expansion. The validity of the truncated higher-twist expansion of the longitudinal structure function at the critical points, and
its implications for the high-inelasticity regime accessible at the center-of-mass energies of the colliders considered here, will be discussed in the next section.

\section{Results}\label{sec:Results}

\begin{figure}[t]
		\centering
	\includegraphics[width=0.3\linewidth]{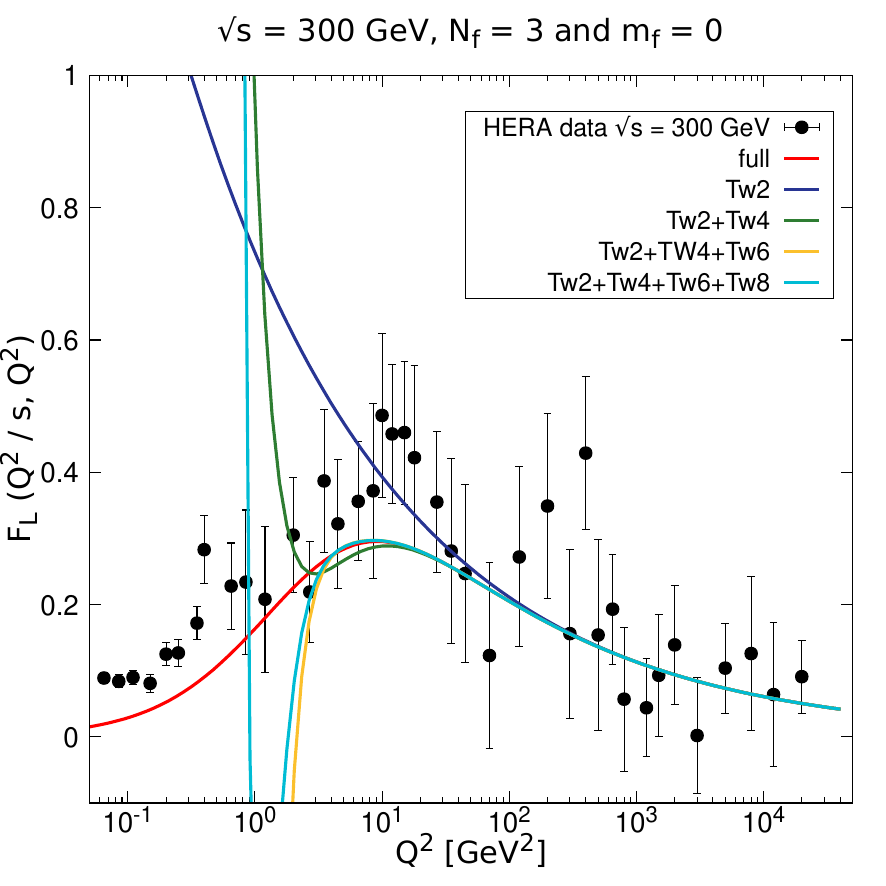}
	\includegraphics[width=0.3\linewidth]{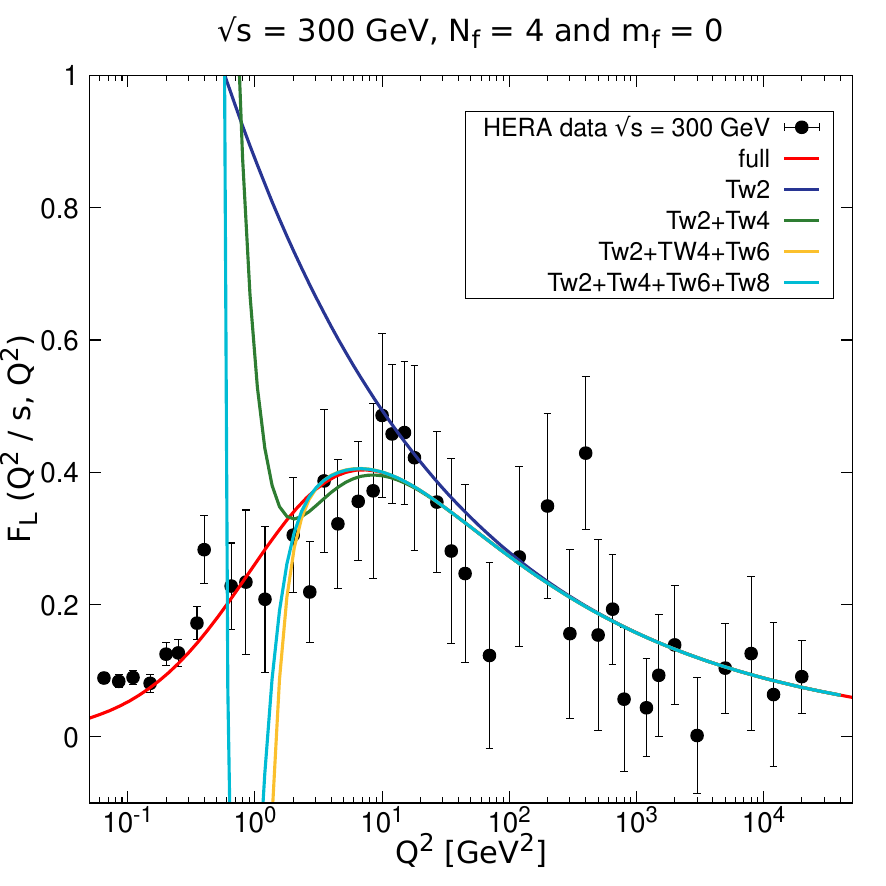}
	\includegraphics[width=0.3\linewidth]{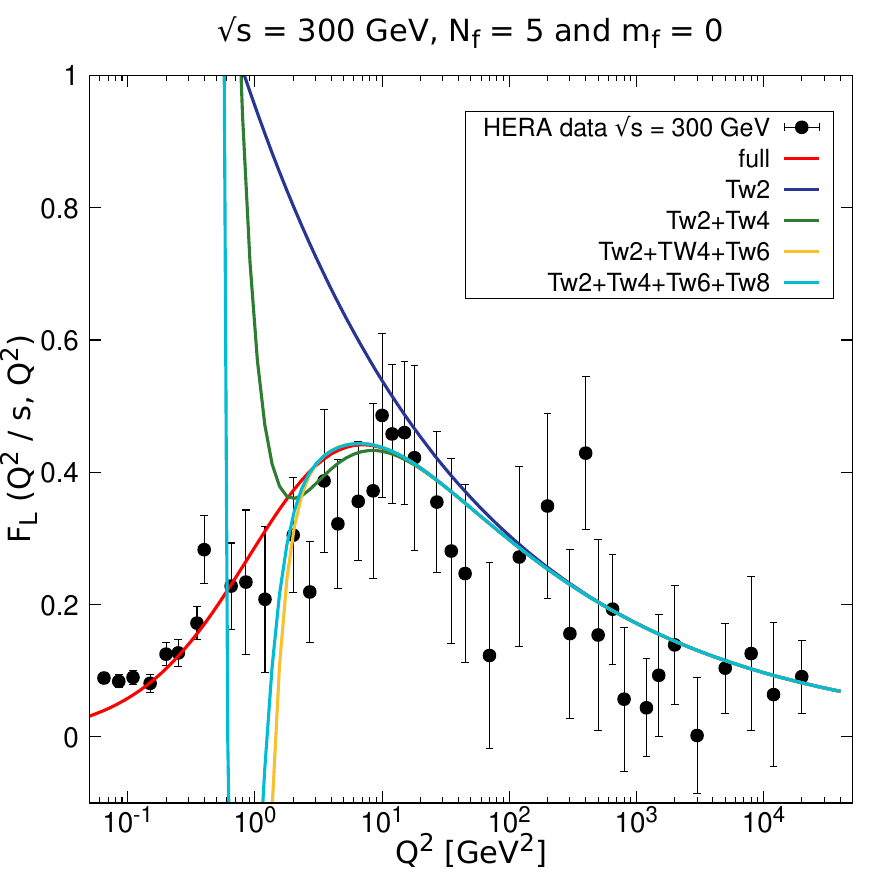}\\
	\includegraphics[width=0.3\linewidth]{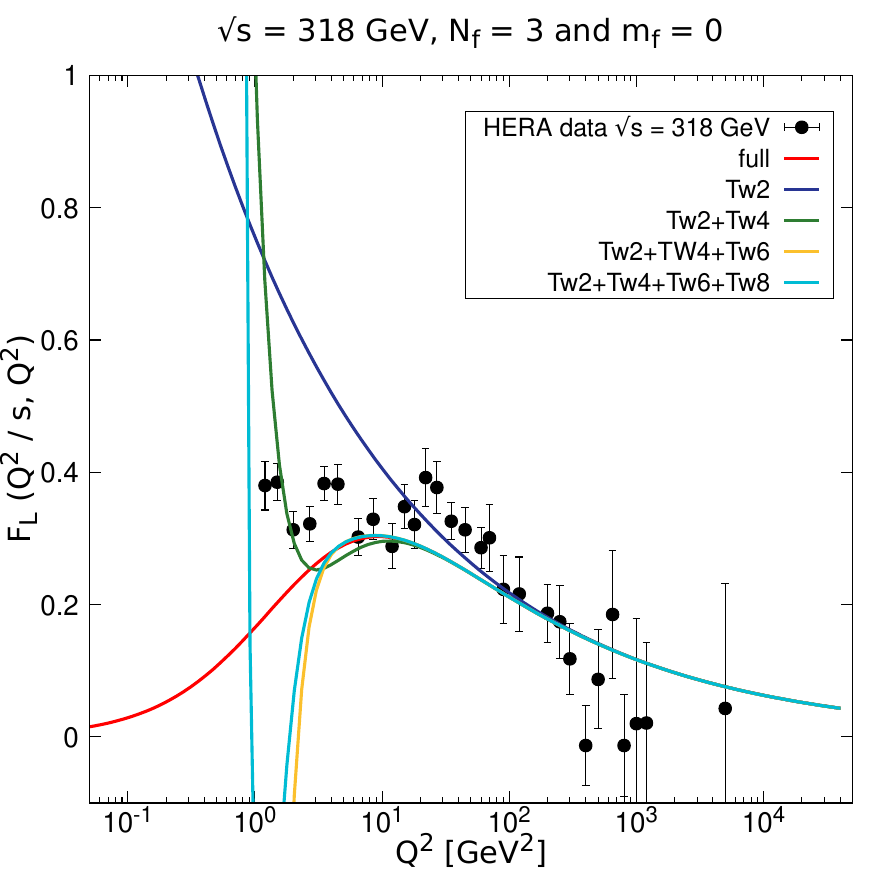}
	\includegraphics[width=0.3\linewidth]{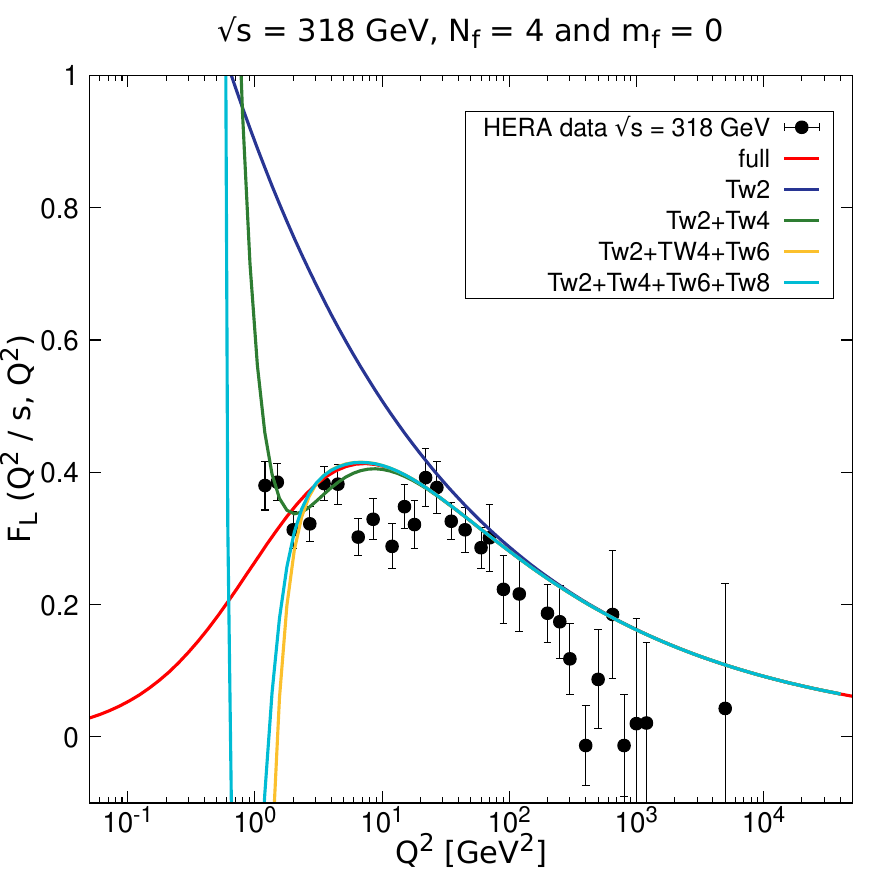}
	\includegraphics[width=0.3\linewidth]{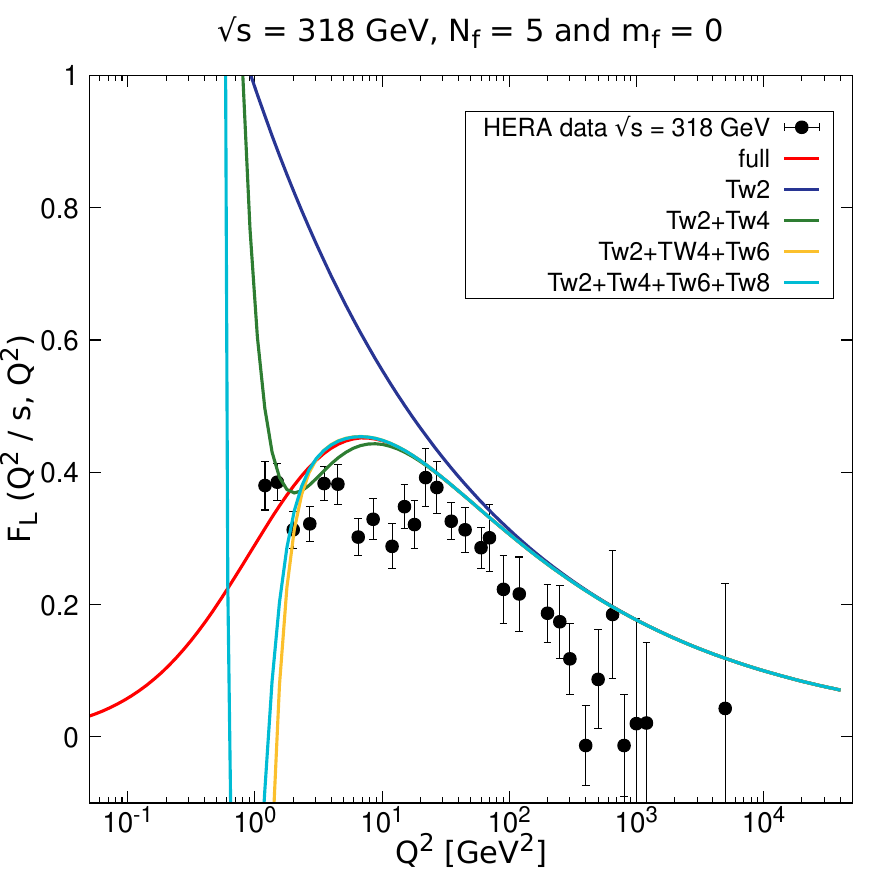}
		\caption{Distinct twists behaviors with $m_f = 0$ and $x_{min} = Q^2 / s$ compared with the HERA data at $ \sqrt{s} = 300 $ GeV and $ \sqrt{s} = 318$ GeV for diferente active flavours, $n_f = 3, 4, 5$}\label{Fig3}
\end{figure}

\begin{figure}[h]
		\centering
		\includegraphics[width=0.3\linewidth]{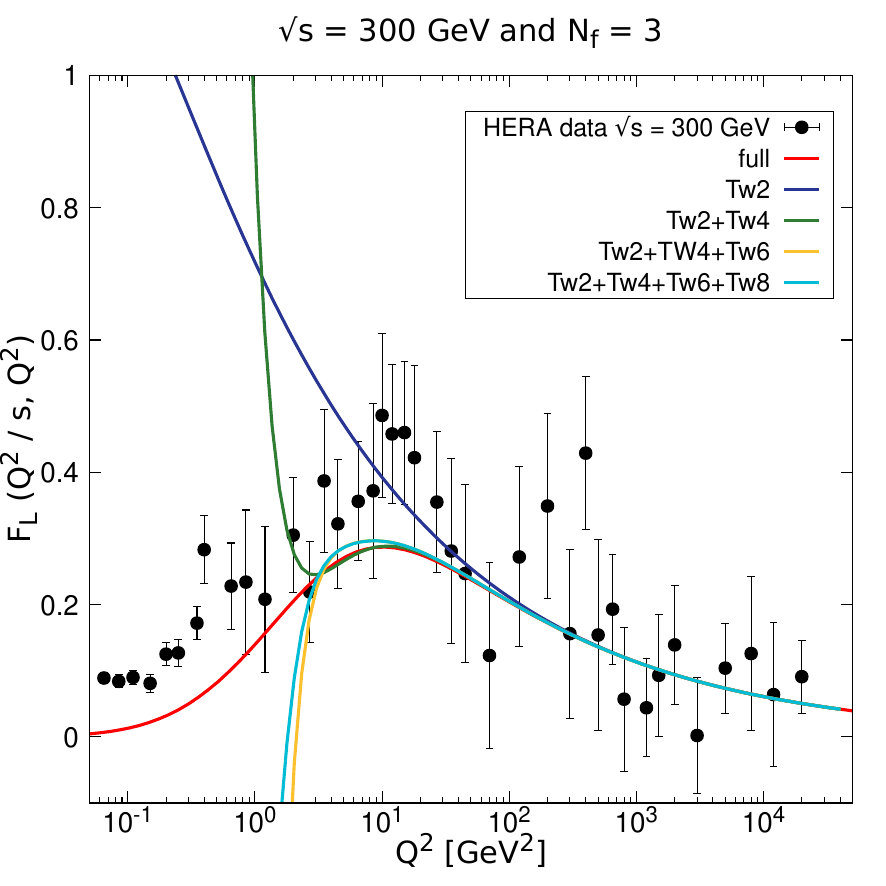}
		\includegraphics[width=0.3\linewidth]{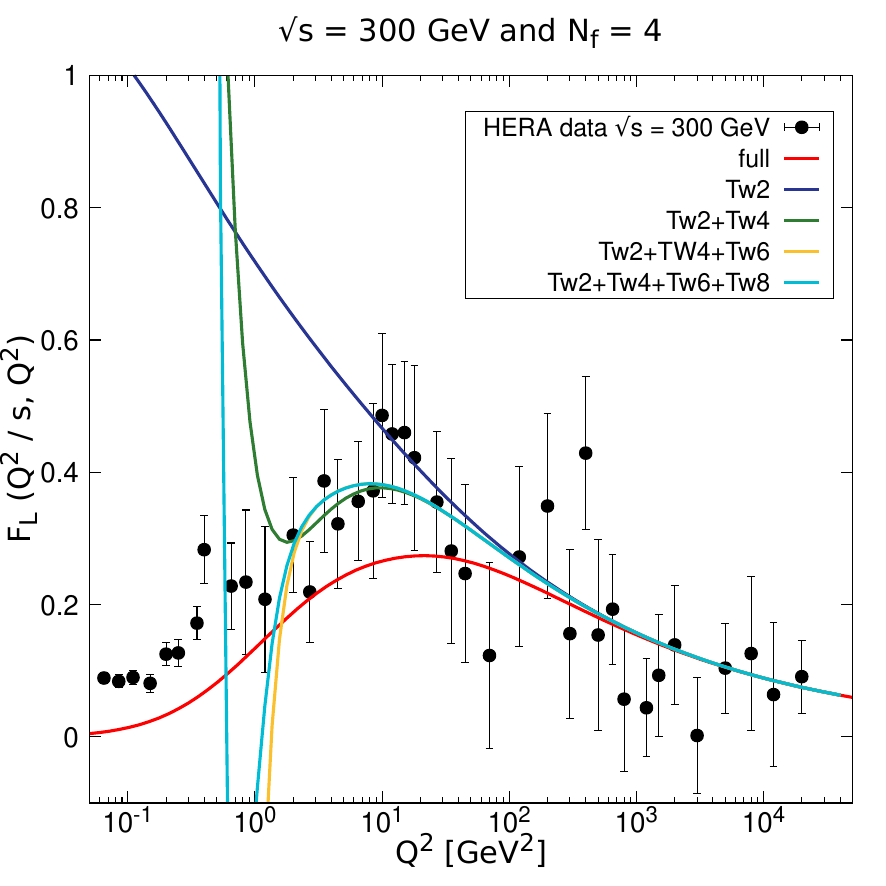}
		\includegraphics[width=0.3\linewidth]{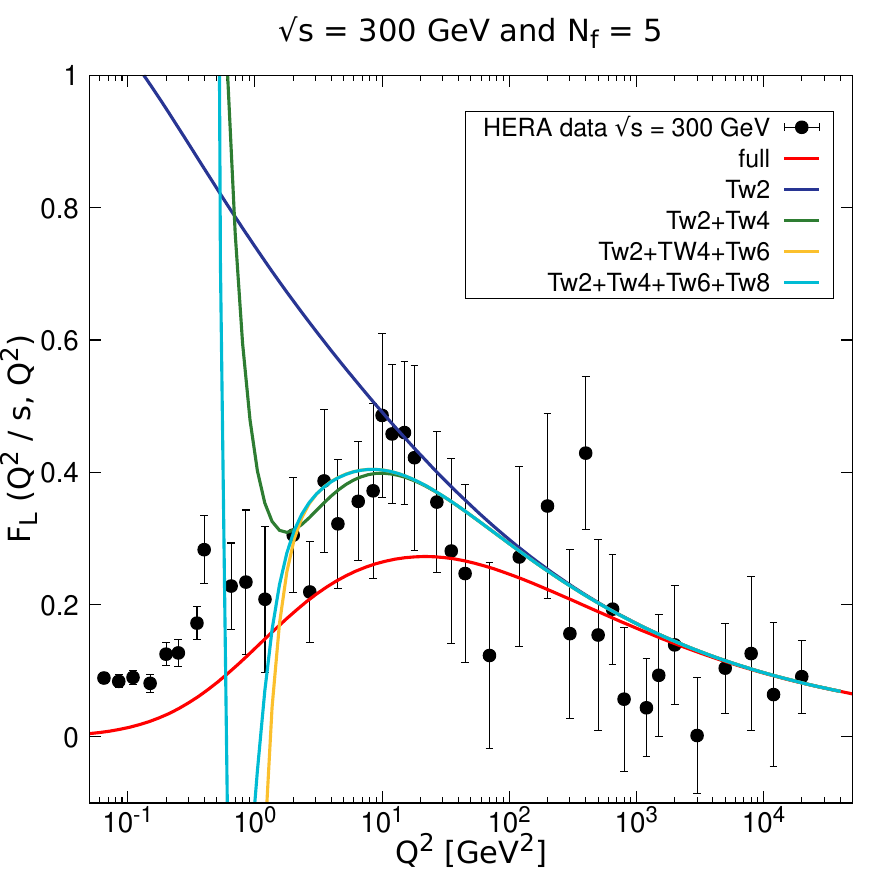}\\
		\includegraphics[width=0.3\linewidth]{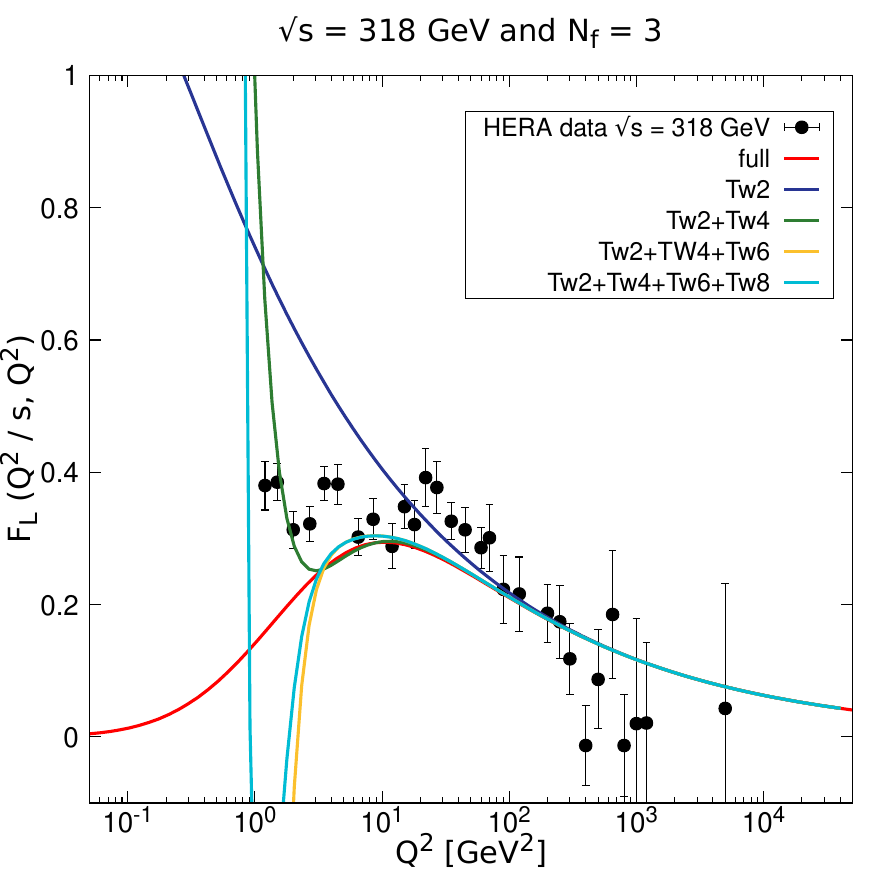}
		\includegraphics[width=0.3\linewidth]{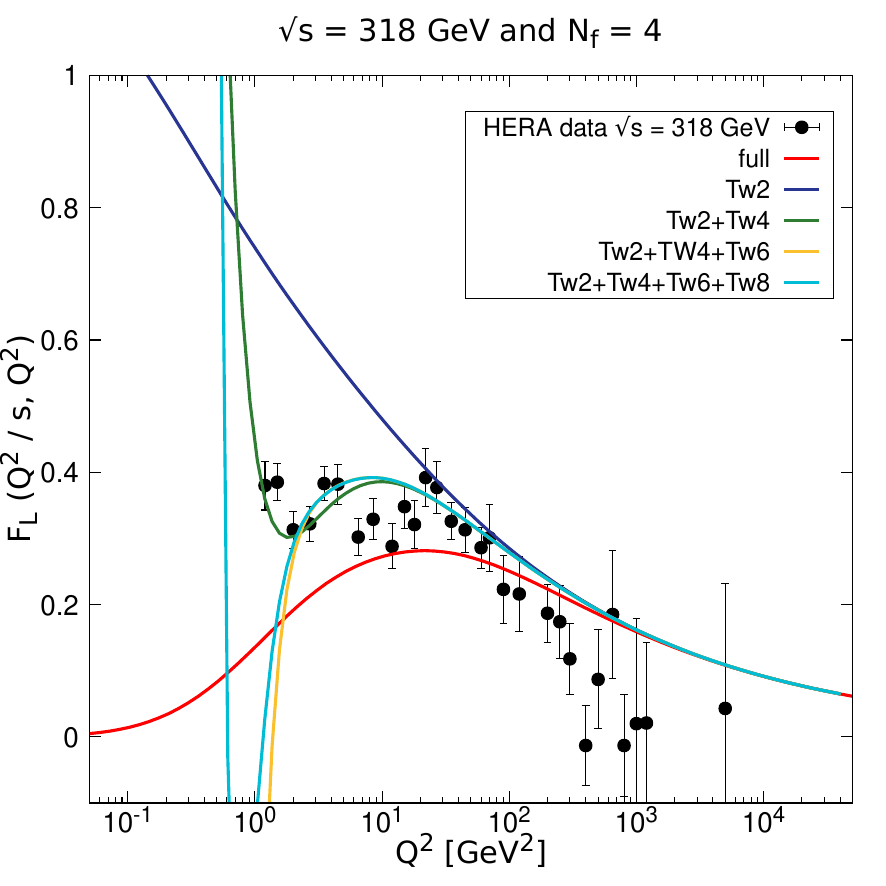}
		\includegraphics[width=0.3\linewidth]{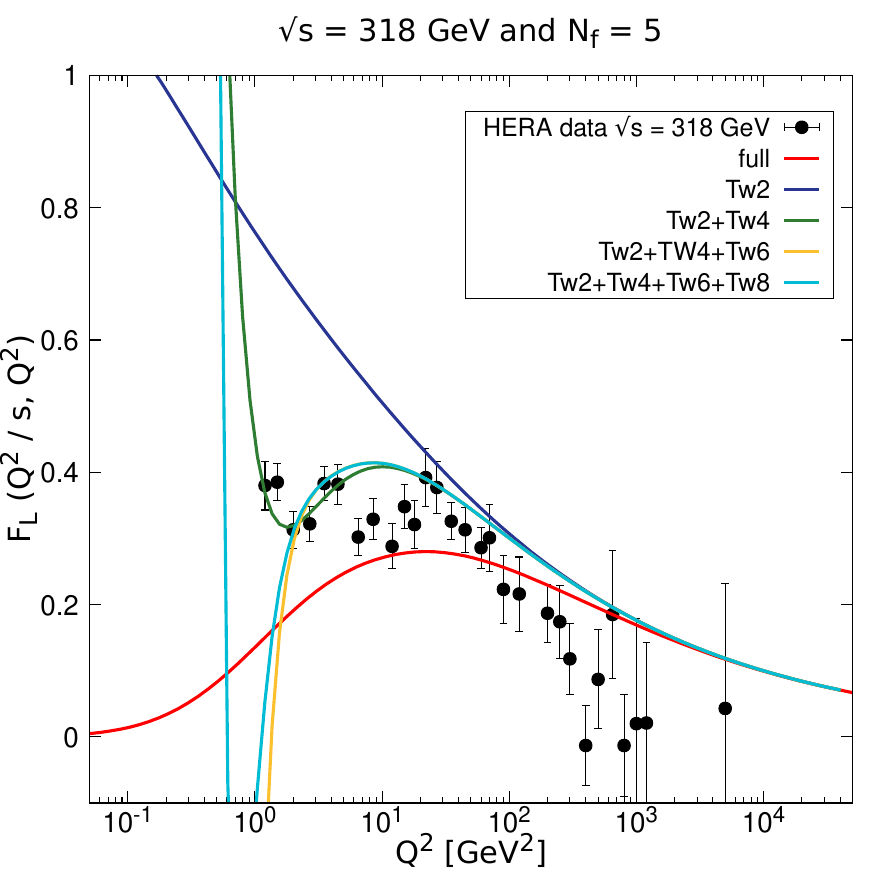}
		\caption{Distinct twists behaviors with $ \tilde{x} \rightarrow x(1 + 4m_f^2 / Q^2)$ compared with the HERA data at $ \sqrt{s} = 300 $ GeV and $ \sqrt{s} = 318$ GeV for diferente active flavours, $n_f = 3, 4, 5$}\label{Fig4}
	\end{figure}

In Figs.~\ref{Fig3} and~\ref{Fig4}, we analyze the longitudinal structure function including higher-twist corrections, with and without the effect of the quark masses in the color-dipole model, as described by Eqs.~(\ref{Xim_eq}) and~(\ref{Xi_eq}), respectively, at high inelasticity. The masses and charges of the active quarks are taken into account for $n_f=3$, $4$ and $5$ at the HERA center-of-mass energies $\sqrt{s}=300$ and $318~\mathrm{GeV}$. The higher-twist corrections to $F_L(Q^2/s,Q^2)$ are compared with the $e^+p$ HERA data presented in Tables VIII and IX of Ref.~\cite{Taylor}. The comparison is performed at the $(x,Q^2)$ values of the HERA bins; the curve $x=Q^2/s$ is a theoretical boundary corresponding to $y=1$. In Fig.~\ref{Fig3}, we show the individual twists, obtained from Eq.~(\ref{Xi_eq}) with $m_f=0$, for $F_L(Q^2/s,Q^2)$, and compare them
with the HERA data at $\sqrt{s}=300$ and $318~\mathrm{GeV}$ for $n_f=3$, $4$ and $5$. Among the truncations considered, TW$_{2+4}$ is the one we retain: it reproduces the full eikonal result in the region $\xi<1$, where the expansion in powers of $\xi$ is under theoretical control. For $\xi\gtrsim1$, the individual twist terms remain finite, but the truncated series is no longer systematically improvable, and the full eikonal result must be used as the reference. This is not a statement about
the absence of higher-twist dynamics, but about the breakdown of the power expansion as a quantitative tool. For the HERA center-of-mass energies, the region $\xi>1$ is reached at low $Q^2$, where the truncated expansion is no longer under theoretical control and the full eikonal result must be used as the reference.
\par 
In Figs.~\ref{Fig3} and~\ref{Fig4}, the left, middle and right panels correspond to $n_f=3$, $4$ and $5$, respectively. In the kinematic range shown, $F_L$ increases with $n_f$, as expected from the additional quark contributions. The effect of the quark masses in $\xi$, Eq.~(\ref{Xim_eq}), is visible in Fig.~\ref{Fig4} as a reduction of $F_L$ relative to Fig.~\ref{Fig3}: the mass correction reduces $\xi$ at fixed
$Q^2$, and the reduction grows with $n_f$ because heavier quarks produce a larger mass correction. The effect is most visible in the twist-2 term, which dominates $F_L$ in the region shown. In Fig.~\ref{Fig4}, the TW$_{2+4}$ truncation is the one that approaches the full eikonal result most closely in the region $\xi<1$, consistent with the discussion above.
\par
\begin{figure}[t]
		\includegraphics[width=0.3\linewidth]{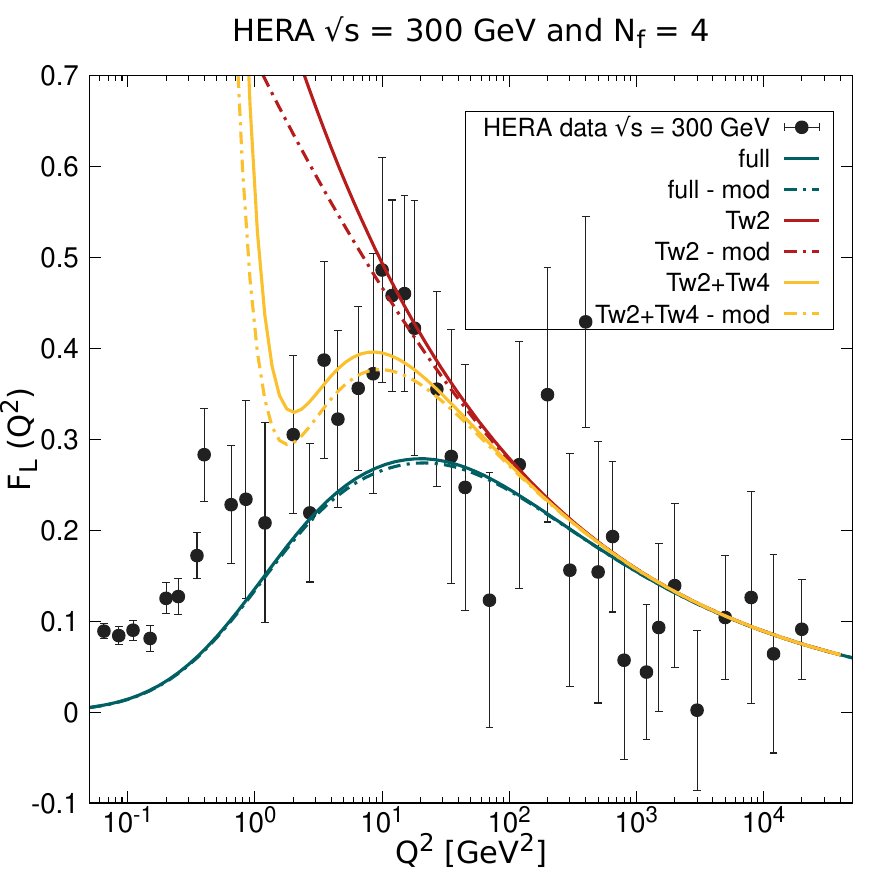}
		\includegraphics[width=0.3\linewidth]{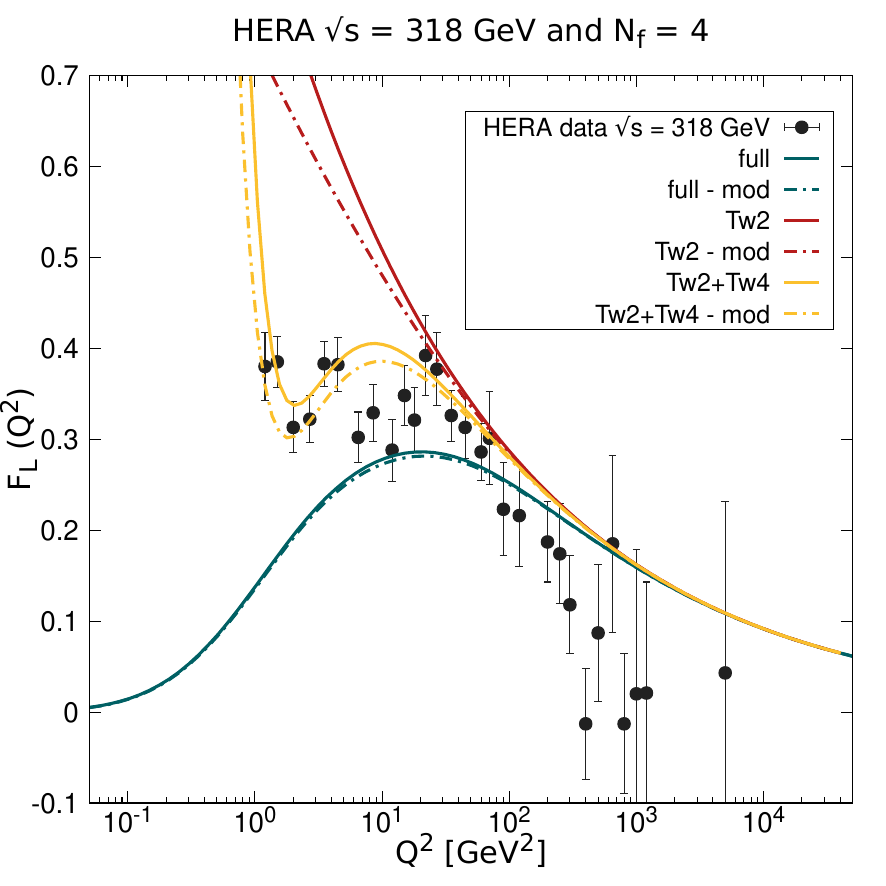}\\ 
        \includegraphics[width=0.3\linewidth]{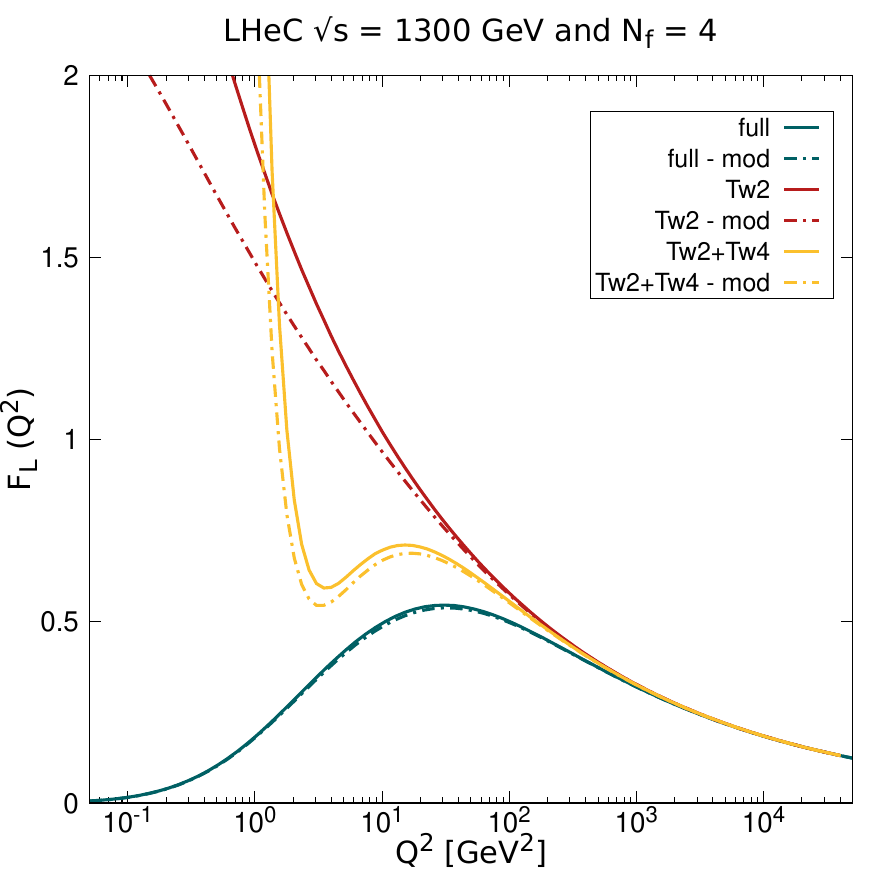}
	      \includegraphics[width=0.3\linewidth]{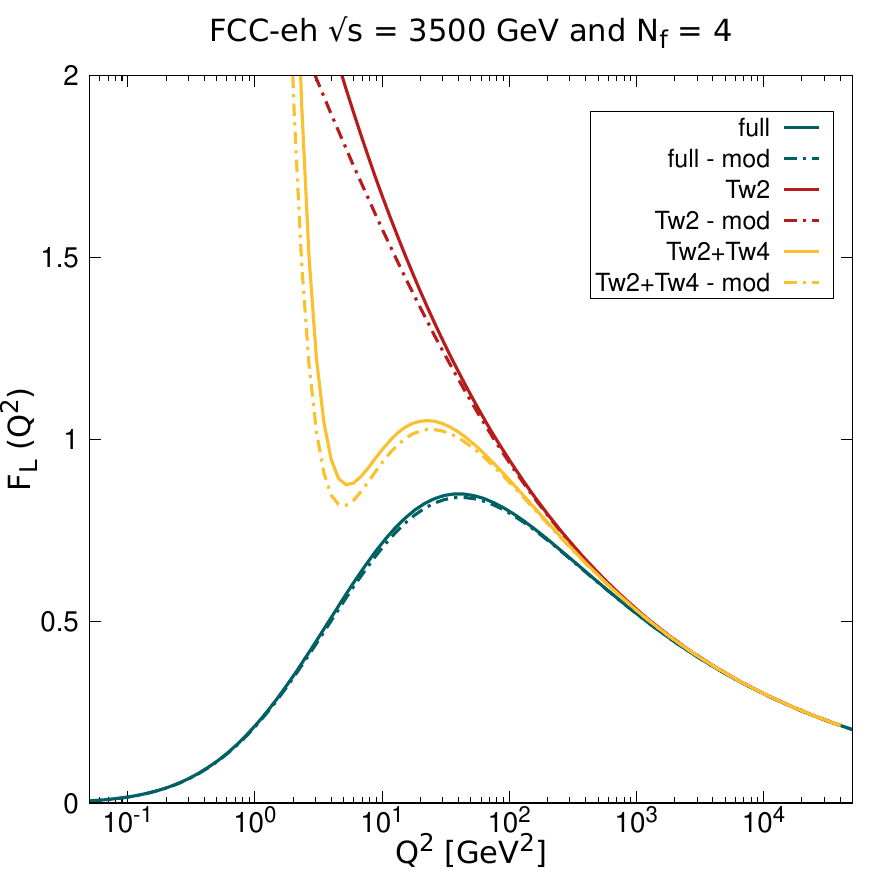}
\caption{The longitudinal structure function in the twist expansion for the twist2+twist4 with (dashed curve) and without
(solid curve) considering  the quark mass $m_{f}$ at $x_{\mathrm{min}}=Q^2/s$ as a function of $Q^2$ is compared with the HERA data at $\sqrt{s}=300~\mathrm{GeV}$ (top left panel) and $318~\mathrm{GeV}$
(top right panel) for the active flavor numbers $n_{f}=4$. At the bottom, we present a comparison between $x$ and $\tilde x$ twists expansion and GBW model compared with the HERA data at LHeC $\sqrt{s} = 1,3$ TeV (left panel) and FCC-eh $\sqrt{s} = 3,5$ TeV (right panel) center-of-mass, for $n_f = 4$.}\label{Fig5}
\end{figure}

In the top panels of Fig.~\ref{Fig5}, we show $F_L(Q^2/s,Q^2)$ for $n_f=4$, obtained with the TW$_{2+4}$ truncation with and without quark-mass effects, together with the full GBW prediction, Eq.~\eqref{Eq:dA}. The results are compared with the HERA data at $\sqrt{s}=300$ and $318~\mathrm{GeV}$, at the $(x,Q^2)$ values of the experimental bins. In the bottom panels, we show our predictions for $F_L(Q^2/s,Q^2)$ at the LHeC and FCC-eh center-of-mass energies, for $n_f=4$, with and without quark-mass effects. Among the truncations considered, TW$_{2+4}$ is the one we retain: it reproduces the full eikonal result in the region $\xi<1$, where the expansion in powers of $\xi$ is under theoretical control. The TW$_{2+4}$ curve is shown across the full kinematic range for completeness; for
$\xi>1$, the individual twist terms remain finite, but the truncated series is no longer systematically improvable, and the full eikonal result must be used as the reference.
\par 

\begin{figure}[t]
\centering
    \includegraphics[width=0.3\linewidth]{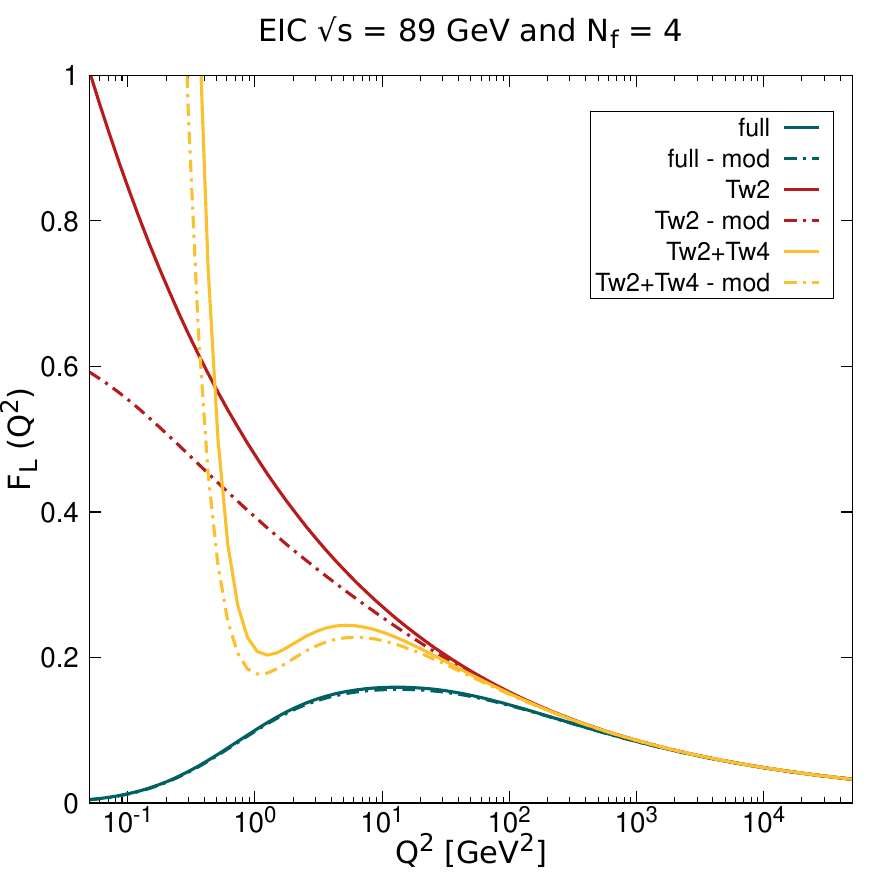}
	\includegraphics[width=0.3\linewidth]{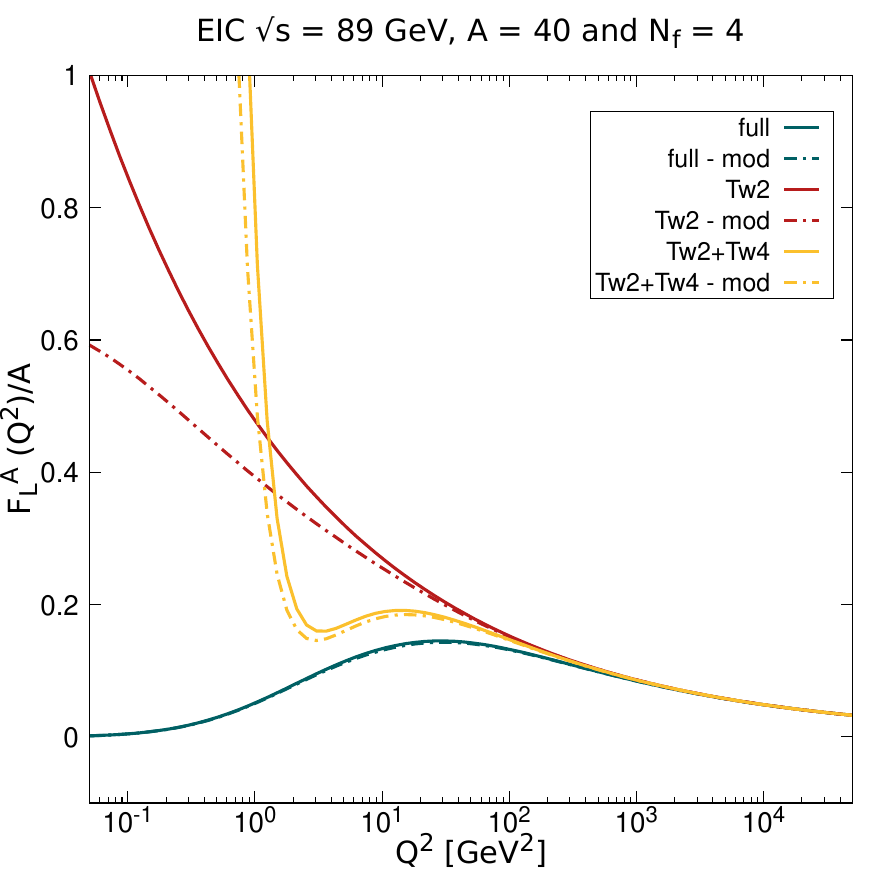}
	\includegraphics[width=0.3\linewidth]{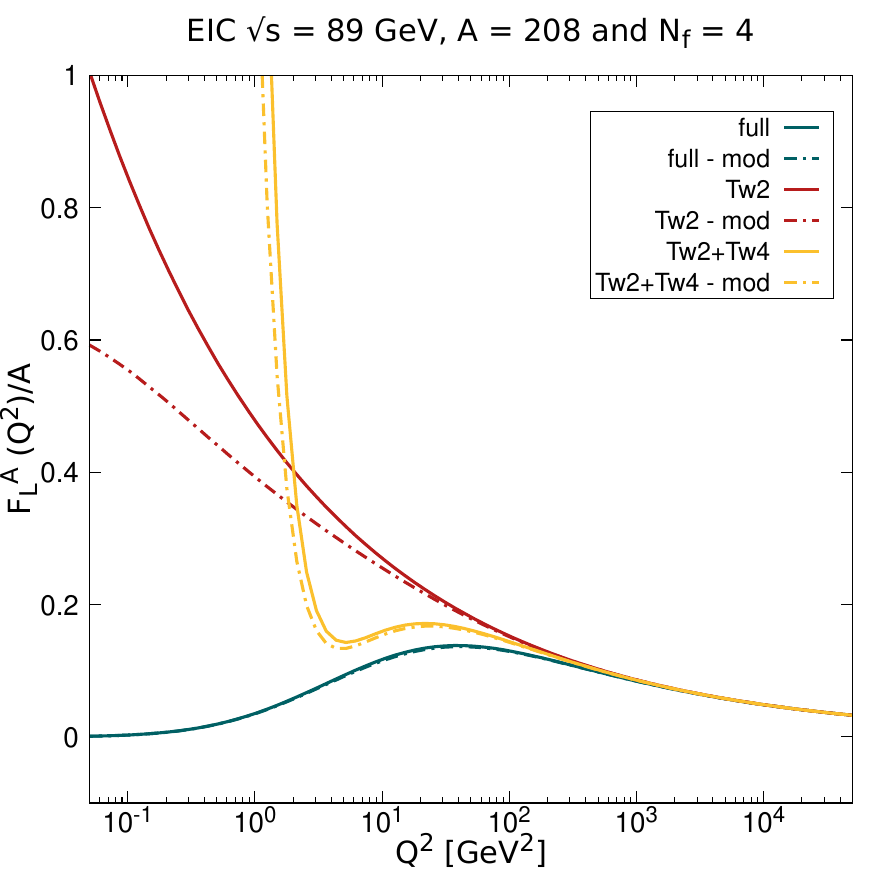}\\
    \includegraphics[width=0.3\linewidth]{FL_Comparison_nf4_1300GeV.pdf}
	\includegraphics[width=0.3\linewidth]{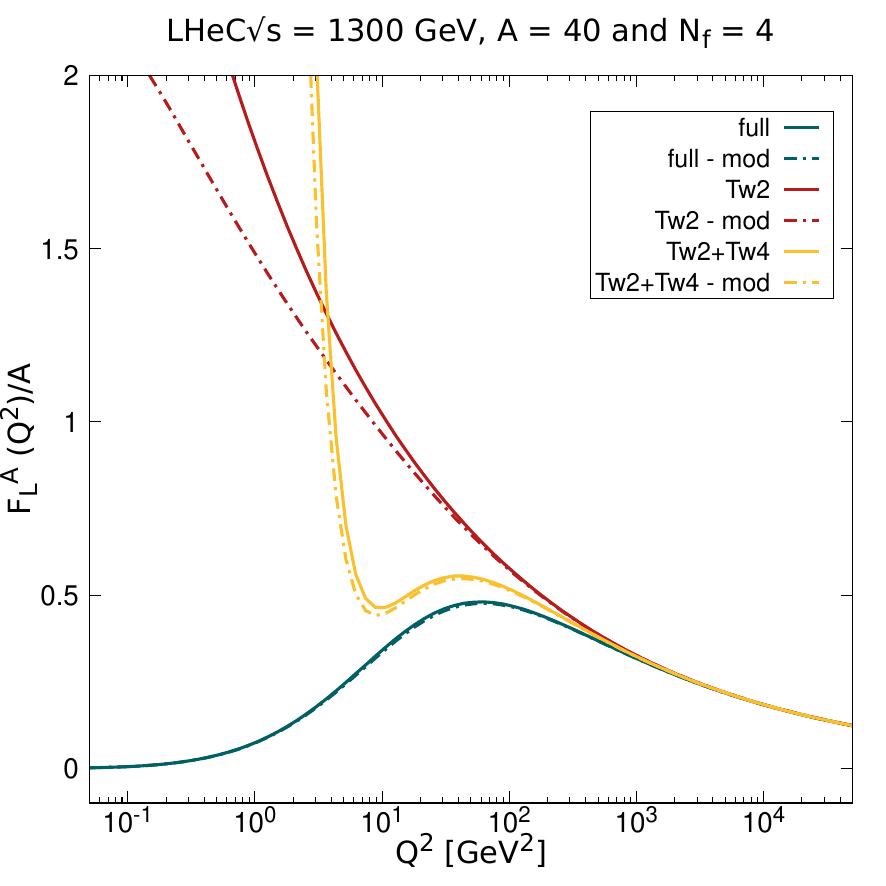}
	\includegraphics[width=0.3\linewidth]{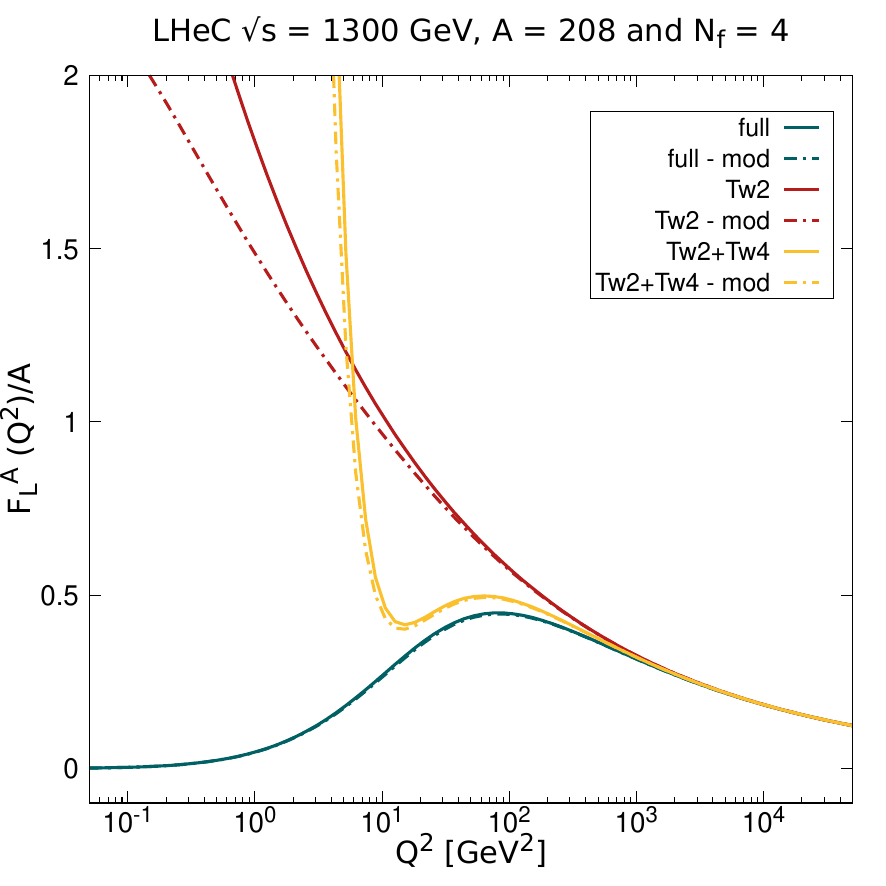}\\
    \includegraphics[width=0.3\linewidth]{FL_Comparison_nf4_3500GeV.pdf}
	\includegraphics[width=0.3\linewidth]{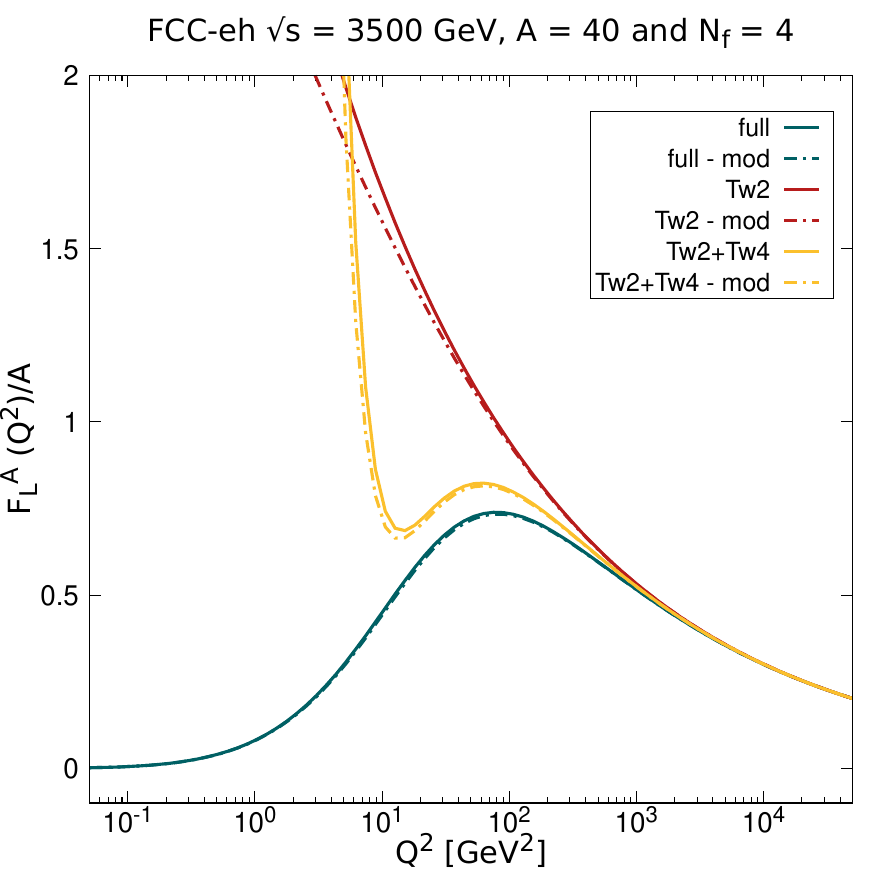}
	\includegraphics[width=0.3\linewidth]{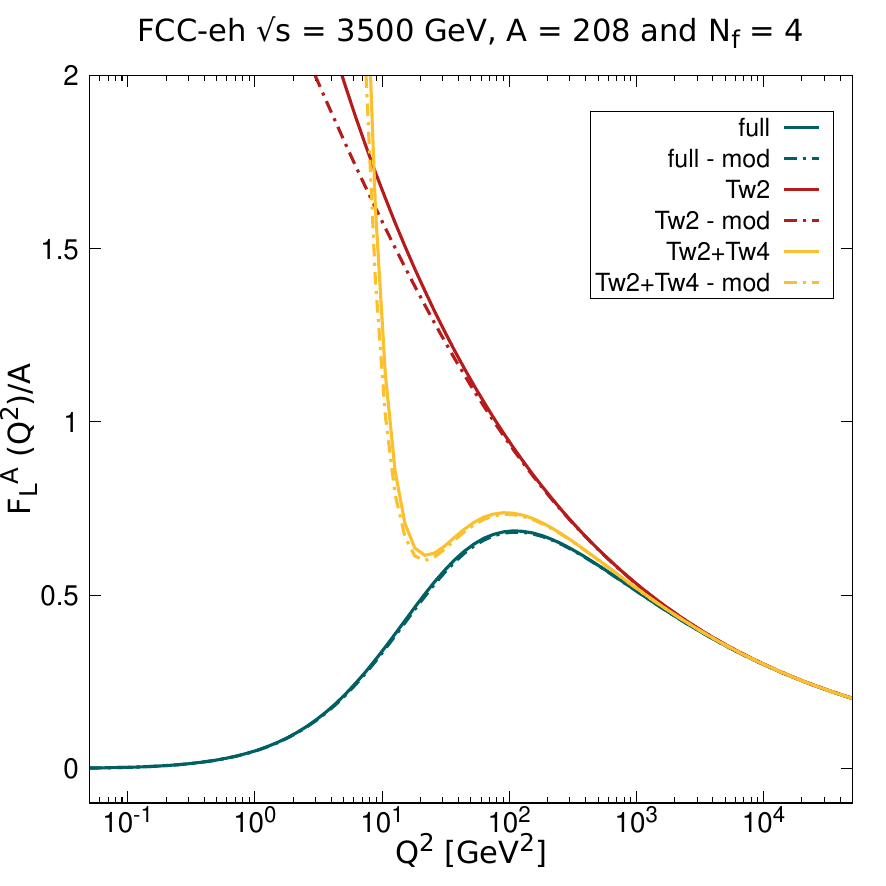}\\
	\caption{Comparison between $x$ and $\tilde x$ twists expansion and GBW model at EIC $\sqrt{s} = 89$ GeV center-of-mass (top panels), for $n_f = 4$ and mass number $A = 1$ )p) on the left panel $A=40$ (Ca) on the center panel and $A=208$ (Pb) in the right panel. At center row, are the plots for the LHeC center of mass $s\sqrt = 1300$ GeV. The FCC-eh energy $\sqrt s = 3500$GeV analyses are presented at the bottom row.}\label{Fig6}
\end{figure}

In Fig.~\ref{Fig6}, we present our predictions for the per-nucleon
longitudinal structure function $(1/A)F_L^A(Q^2/s,Q^2)$ at the
center-of-mass energies of future electron-hadron colliders: EIC
($\sqrt{s}=89~\mathrm{GeV}$), LHeC ($\sqrt{s}=1.3~\mathrm{TeV}$) and FCC-eh ($\sqrt{s}=3.5~\mathrm{TeV}$). The figure shows $F_L(Q^2/s,Q^2)$
for $n_f=4$, obtained with the TW$_{2+4}$ truncation with and without quark-mass effects, together with the full eikonal prediction, for $A=1$ (proton), $A=40$ (Ca) and $A=208$ (Pb). The TW$_{2+4}$ curves are displayed across the full kinematic range for completeness; for $\xi<1$ they reproduce the full eikonal result, while for $\xi>1$ the individual twist terms remain finite but the truncated series is no longer systematically improvable, and the full eikonal prediction must be used as the reference. As the mass number increases, the transition to the nonlinear regime, marked by $\xi=1$, shifts towards larger $Q^2$, as expected from the $A^{1/3}$ scaling of the saturation scale. At fixed $Q^2$ and in the region $\xi<1$, the normalized structure function $(1/A)F_L^A$ increases with $A$, reflecting the enhanced gluon density
in heavier nuclei. Because $F_L$ is dominated by the gluonic sector at small $x$, it is particularly sensitive to the nonlinear corrections encoded in the nuclear saturation scale, and the behavior shown in Fig.~\ref{Fig6} provides a qualitative guide for future measurements at electron-ion colliders. Taken together, the results of Figs.~\ref{Fig3}--\ref{Fig6} show that the TW$_{2+4}$ truncation reproduces the full eikonal prediction in the region $\xi<1$, and that the nuclear enhancement of the saturation scale shifts this region towards larger $Q^2$, making the validity domain of the truncated expansion directly accessible at future electron-ion colliders.
\par 

\section{Summary}\label{sec:Summary}
At $y=1$, the reduced cross section reduces to $\sigma_r=F_2-F_L$, so that a nonvanishing $F_L$ directly affects the extraction of $F_2$. We have used this property to test the convergence of the twist expansion of $F_L$ in the color-dipole picture along the kinematic boundary $x=Q^2/s$. The TW$_{2+4+\ldots}$ truncation reproduces the full prediction for $\xi<1$, with the accuracy improving as $\xi\to0$; as $\xi$ approaches unity the truncation error grows, and for $\xi>1$ the individual twist terms remain finite but the expansion in powers of $\xi$ is no longer systematically improvable. This is a breakdown of the truncated series as a quantitative tool, not an absence of higher-twist dynamics. Quark masses and nuclear targets act in opposite directions on the convergence of the series. The quark-mass correction reduces $\xi$ at fixed $Q^2$ and therefore shifts the critical line towards lower $Q^2$, while the nuclear enhancement of the saturation scale, $Q_{s,A}^2=A^{1/3}Q_{s,p}^2$, increases $\xi_A$ and shifts the critical line towards larger $Q^2$. The impact-parameter factorization and the $A^{1/3}$ scaling are phenomenological inputs, not first-principles results of QCD.
\par 
The comparison with the HERA extraction of $F_L$ provides a first phenomenological test of the truncated expansion. TW$_{2+4}$ describes data for $\xi<1$, while for $Q^2\lesssim Q^2_{\rm crit}$ the truncated series fails and the full eikonal result must be used. The critical lines $\xi_A=1$ translate the convergence analysis into a concrete kinematic reach for future electron-ion facilities. In Fig.~\ref{Fig6}, the predictions for $(1/A)F_L^A(Q^2/s,Q^2)$ at the EIC, LHeC and FCC-eh center-of-mass energies, for $A=1$, $40$ and $208$, show how the nuclear enhancement of $Q_s$ shifts the transition region $\xi_A\sim1$ towards larger $Q^2$. In the region $\xi<1$, the normalized structure function $(1/A)F_L^A$ increases with $A$, reflecting the enhanced gluon density in heavier nuclei, and the $A$-dependence of the prediction provides a direct handle on the nonlinear corrections encoded in the saturation scale. The EIC covers the transition region $\xi_A\sim1$ for a broad range of $A$, while LHeC and FCC-eh extend the reach to larger $Q^2$, where the expansion is under better control but the nuclear enhancement of $Q_s$ can still make higher-twist effects visible.
\par 
The results presented here motivate a natural extension of this analysis. A future experimental analysis of $F_L^{A}$ will allow us to probe the presence of nonlinear effects in the QCD dynamics. Since nuclear diffractive observables are particularly sensitive to these effects, the present study motivates an investigation of the impact of higher-twist corrections on the nuclear diffractive structure functions.

\begin{acknowledgments}
The authors would like to thank V.~P.~Gonçalves for fruitful discussions. Y.~B.~Bandeira was financed, in part, by the São Paulo Research Foundation (FAPESP), Brazil. Process Number 2025/14161-3. G. R. Boroun from Razi University is grateful for the financial support for this project. \\
\end{acknowledgments}

\end{document}